\documentclass[twocolumn,aps,prd,preprintnumbers,groupedaddress,tightenlines,nofootinbib,floatfix,10pt,reprint,superscriptaddress]{revtex4-2}

\usepackage{amssymb,amsmath,hyperref,xcolor}
\hypersetup{
    colorlinks=true,
    linkcolor=blue,
    citecolor=blue,
    urlcolor=blue,
}

\usepackage[normalem]{ulem}

\usepackage{bm}
\usepackage{color,xcolor}
\usepackage{soul}
\usepackage{placeins}
\usepackage{graphicx,multirow,tabularx}

\renewcommand{\Re}{\textrm{Re}}
\renewcommand{\Im}{\textrm{Im}}

\newcommand{\Nsite}{N_{\rm site}}
\newcommand{\Nc}{N_{\rm c}}
\newcommand{\Nf}{N_{\rm f}}
\newcommand{\Nt}{N_t}

\newcommand{\hatP}{\hat{P}}
\newcommand{\hatOmega}{\hat{\Omega}}

\newcommand{\trC}{\mathrm{tr}_{\rm C}}
\newcommand{\Tr}{\mathrm{Tr}}

\usepackage{multirow}
\begin{document}

\preprint{YITP-26-200, J-PARC-TH-0345, UTHEP-828}

\title{Locating critical point in heavy-quark QCD through Lee-Yang zeros}

\author{Tatsuya Wada}
\email[]{tatsuya.wada@yukawa.kyoto-u.ac.jp}
\affiliation{
  Yukawa Institute for Theoretical Physics, Kyoto University, Kyoto, 606-8502, Japan}

\author{Masakiyo Kitazawa}
\affiliation{
  Yukawa Institute for Theoretical Physics, Kyoto University, Kyoto, 606-8502, Japan}
\affiliation{
  J-PARC Branch, KEK Theory Center,
  Institute of Particle and Nuclear Studies, KEK, Tokai, Ibaraki 319-1106, Japan}

\author{Kazuyuki Kanaya}
\affiliation{
  Department of Physics, Institute of Pure and Applied Sciences, University of Tsukuba,
  Tsukuba, Ibaraki 305-8571, Japan}

\date{\today}

\begin{abstract}
We investigate the critical point in the heavy-quark region of finite-temperature QCD in lattice-QCD Monte Carlo simulations at $N_t=6$ using the Lee-Yang-zero ratio method. The Lee-Yang zeros (LYZs) in the complex quark-mass plane are determined in Monte Carlo simulations based on the hopping-parameter expansion for aspect ratios up to $LT=N_x/N_t=18$. We find that the resulting LYZs show sizable deviations from the leading finite-size scaling (FSS) behavior. The location of the critical point is therefore determined by an extrapolation to the thermodynamic limit incorporating the finite-size corrections to the leading FSS. The result is consistent with the previous one obtained by using the Binder-cumulant method within statistics.
\end{abstract}

\maketitle

\section{Introduction}
\label{sec:intro}

Quantum chromodynamics (QCD) is expected to have various critical points (CPs) in the parameter space spanned by variables such as temperature ($T$), baryon chemical potential ($\mu_{\rm B}$), and quark masses~\cite{Hasenfratz:1983ce,Pisarski:1983ms,Asakawa:1989bq,Son:2000xc,Kitazawa:2002jop,Cohen:2013zja,Endrodi:2015oba,Guenther:2020jwe,DElia:2021yvk,Philipsen:2021qji}. Whenever a CP exists, the singular part of the free energy around it is governed by universal scaling functions that depend only on the universality class. The search for the CP at nonzero $\mu_{\rm B}$ using this universality is one of the central goals in the field, and has been extensively pursued through lattice QCD simulations, heavy-ion collision experiments, and theoretical studies~\cite{Asakawa:2015ybt,Bzdak:2019pkr,Ratti:2020oro,Guenther:2020jwe,STAR:2021iop,STAR:2025zdq,Philipsen:2021qji,Borsanyi:2025ttb,Pihan:2026xng}.

QCD is expected to have other CPs at $\mu_{\rm B}=0$ when the quark masses are varied away from their physical values, as nicely summarized in the Columbia
plot~\cite{Pisarski:1983ms,Brown:1990ev,Philipsen:2021qji}. One of them appears in the heavy quark-mass region. In the heavy-quark limit, QCD reduces to the pure SU(3) Yang-Mills theory, which has a first-order deconfinement transition at nonzero $T$. As the quark mass is lowered from that limit, this first-order transition weakens
and terminates at a CP~\cite{Hasenfratz:1983ce,Alexandrou:1998wv,Saito:2011fs,Fromm:2011qi,Saito:2013vja,Ejiri:2019csa,Cuteri:2020yke,Kiyohara:2021smr,Ashikawa:2024njc,Szymanski:2026dbs}. We refer to this CP, which belongs to the three-dimensional $Z(2)$ universality class, as the heavy-quark CP. An attractive feature of this CP is that it can be investigated directly using lattice QCD Monte Carlo simulations, in contrast to the CP at nonzero $\mu_{\rm B}$, where the sign problem arising from the complex fermion determinant prevents the direct application of standard Monte Carlo methods. The heavy-quark CP thus provides an ideal testing ground for developing and validating methods to locate CPs in QCD.

Recently, the analytic structure of the partition function, especially the Lee-Yang zeros (LYZs)~\cite{Lee:1952ig,Yang:1952be} and the Lee-Yang edge singularity (LYES)~\cite{Fisher:1978pf}, has received much attention as a tool for locating CPs in QCD~\cite{Ejiri:2005ts,Nagata:2014fra,Wakayama:2018wkc,Basar:2021gyi,Connelly:2020gwa,An:2016lni,Rennecke:2022ohx,Johnson:2022cqv,Karsch:2023rfb,Skokov:2024fac,Wada:2026qzt}. The LYZs are zeros of the partition function in a finite volume, which appear in the complex external-field space. In the large-volume limit, they become dense and form lines in the complex plane. The endpoints of these lines are called LYESs, which are quantities characterizing the non-analytic structure of the free energy density in the thermodynamic limit near a CP. In Refs.~\cite{Dimopoulos:2021vrk,Ding:2024sux,Clarke:2024ugt,Goswami:2024jlc,Basar:2023nkp,Schmidt:2025ppy,Adam:2025phc,Adam:2025pii,Clarke:2026ifa}, the location of the LYZ in the complex $\mu_{\rm B}$ plane closest to the real axis has been investigated from lattice QCD data at zero and purely imaginary $\mu_{\rm B}$ using Pad\'e approximants. The location of the CP is then estimated by regarding the estimated first LYZ as the LYES and using its scaling behavior near the CP. However, lattice QCD simulations are inevitably performed at finite volume, where the LYZs have finite deviations from the LYES~\cite{Wada:2026qzt}. As this deviation becomes particularly important near a CP, an analysis of LYZs based on finite-size scaling (FSS)~\cite{Binder:1981sa,Pelissetto:2000ek,Binder:2001ha,Wada:2026qzt} is necessary for their proper description.

To exploit the FSS of LYZs for locating a CP, we proposed focusing on ratios of the imaginary parts of two LYZs in Refs.~\cite{Wada:2024qsk,Wada:2025jpsj}. In this approach, which we refer to as the LYZ ratio (LYZR) method, the CP is determined from the intersection point of the LYZRs computed for different system sizes $L$, as in the Binder-cumulant method~\cite{Binder:1981sa}. 
The values of the LYZRs at the intersection point are universal numbers specific to the universality class. The LYZR and Binder-cumulant methods offer independent and complementary approaches to locating a CP, allowing for mutual cross-checks and enhancing the reliability of both analyses. Further comparisons between the LYZR and Binder-cumulant methods are presented in Refs.~\cite{Wada:2024qsk,Wada:2025jpsj}.
The LYZR method has been successfully applied to locate the CP in the three-dimensional three-state Potts~\cite{Wada:2024qsk} and Ising~\cite{Wada:2025jpsj} models, whose CPs both belong to the $Z(2)$ universality class. The universal intersection values of the LYZRs for this universality class have also been determined in Ref.~\cite{Wada:2025jpsj}.

In the present study, as the first application of the LYZR method to lattice-QCD simulations, we investigate LYZs in the complex quark-mass plane near the heavy-quark CP~\footnote{Preliminary results of this study
have been reported in Refs.~\cite{Wada:2024lat,Kitazawa:2024qchsc}.}. We then construct the LYZR from the first and second LYZs and use it to determine the location of the CP. The location of the heavy-quark CP has previously been investigated in lattice simulations using the Binder-cumulant method~\cite{Cuteri:2020yke,Kiyohara:2021smr,Ashikawa:2024njc}. We perform our numerical analyses using the dataset generated in Ref.~\cite{Ashikawa:2024njc} for a temporal lattice size of $N_t=6$ and aspect ratios up to $N_x/N_t=18$. We show that, by taking finite-size corrections into account, the LYZR method yields results consistent with those of the Binder-cumulant method within statistical uncertainties and achieves comparable precision.

In Ref.~\cite{Ashikawa:2024njc}, lattice-QCD Monte Carlo simulations were performed using a method based on the hopping-parameter expansion (HPE)~\cite{Rothe:1992nt}, which roughly corresponds to an expansion in the inverse quark mass. In this method, gauge configurations are generated with the leading-order (LO) action of the HPE for temporal-winding and non-winding terms. The effects of higher-order terms are then taken into account by reweighting. This method has been shown to enable efficient Monte Carlo simulations on large spatial volumes while suppressing the truncation errors of the HPE near the heavy-quark CP at $N_t=6$~\cite{Ashikawa:2024njc}. In the present study, we investigate the LYZs and the LYZR within the same simulation setting, as described in Sec.~\ref{sec:setup}. This allows one to compare the LYZR and Binder-cumulant methods directly under identical numerical conditions. 

In the Binder-cumulant analyses in Refs.~\cite{Cuteri:2020yke,Kiyohara:2021smr,Ashikawa:2024njc}, deviations from the leading FSS behavior were observed in the numerical results. In particular, we found in Ref.~\cite{Ashikawa:2024njc} that finite-size corrections remain non-negligible even for large aspect ratios $LT\gtrsim12$. In the present study, we observe similar behavior in the LYZR. We thus perform an extrapolation to the thermodynamic limit taking finite-size corrections into account.

In Ref.~\cite{Wada:2025jpsj}, we also proposed an alternative intersection method using a single rescaled LYZ. We apply this method, which we call the single-LYZ method, to the heavy-quark CP using the first LYZ obtained in the above analysis. We find that this method is useful for determining the approximate location of the heavy-quark CP. We, however, also find that the rescaled LYZ exhibits non-negligible nonlinear behavior near the CP, which complicates the fit analysis for precisely locating the CP.

This paper is organized as follows. In 
Sec.~\ref{sec:lyzr}, we introduce the LYZR method. Section~\ref{sec:setup} describes the simulation setup, including the HPE
and the multipoint reweighting method.
We then show our numerical results on the LYZR method and the single-LYZ method in Secs.~\ref{sec:results} and~\ref{sec:single}, respectively. The final section is devoted to our conclusions.

\section{Lee-Yang zeros and the LYZR method}
\label{sec:lyzr}

In this section, we summarize the LYZR method~\cite{Wada:2024qsk}. 
We first present it in the Ising model in Sec.~\ref{sec:lyz_ising}, and then apply it to the CP in general systems in Sec.~\ref{sec:lyzr_hqqcd}.

\subsection{LYZs and the LYZR method in the Ising model}
\label{sec:lyz_ising}

The heavy-quark CP is expected to belong to the three-dimensional $Z(2)$ universality class~\cite{Pisarski:1983ms,Karsch:2000xv,Karsch:2001ya},
i.e.\ the universality class of the three-dimensional Ising model. 
This CP has two relevant parameters, the reduced temperature $t$ and the external
magnetic field $h$, where the CP is located at $(t,h)=(0,0)$ and a first-order transition line extends along $h=0$ for $t<0$~\cite{Wada:2025jpsj}.
On a cubic lattice of size $L^3$, the partition function $Z_{\rm Ising}(t,h,L)$ is positive for real
$t$ and $h$, and satisfies $Z_{\rm Ising}(t,h,L)=Z_{\rm Ising}(t,-h,L)$. 
For a given real $t$, $Z_{\rm Ising}(t,h,L)$ can vanish for $h\in\mathbb{C}$. The values of $h$ satisfying
$Z_{\rm Ising}(t,h,L)=0$ are called the LYZs~\cite{Lee:1952ig,Yang:1952be}.
According to the Lee-Yang circle theorem, the LYZs lie on the imaginary $h$ axis in the Ising model~\cite{Lee:1952ig}. We denote the LYZs with $\Im h>0$ by $h=h_{\rm LY}^{(n)}(t,L)$, labeled
so that $0<\Im h_{\rm LY}^{(1)}<\Im h_{\rm LY}^{(2)}<\cdots$. Each zero is accompanied by a zero in the lower-half plane at $h=-h_{\rm LY}^{(n)}(t,L)$.

Near the CP, the singular part of the partition function obeys the finite-size scaling (FSS) hypothesis~\cite{Pelissetto:2000ek,Binder:2001ha} 
\begin{align}
  Z_{\rm Ising}(t,h,L) = \tilde Z\bigl(L^{y_t}t,\,L^{y_h}h\bigr),
  \label{eq:FSS_Ising}
\end{align}
with the scaling dimensions~\cite{Chang:2024whx}
\begin{align}
    y_t = 1.58737472(29), &&
    y_h = 2.481851194(24) .   
    \label{eq:ytyh}
\end{align}
Since the LYZs are the zeros of the partition function, from Eq.~\eqref{eq:FSS_Ising} they satisfy the scaling law~\cite{Itzykson:1983gb,Wada:2024qsk}
\begin{align}
  L^{y_h}\,h_{\rm LY}^{(n)}(t,L)
  = \tilde h_{\rm LY}^{(n)}\bigl(L^{y_t}t\bigr),
  \label{eq:LYZ_FSS}
\end{align}
where $\tilde h_{\rm LY}^{(n)}(\tilde t\,)$ denotes the $n$th zero of
$\tilde Z(\tilde t,\tilde h)$, i.e.\ $\tilde Z(\tilde t,\tilde h_{\rm LY}^{(n)}(\tilde t\,))=0$.

The LYZs $h_{\rm LY}^{(n)}(t,L)$ behave differently on the first-order ($t<0$) and crossover ($t>0$) sides at large $L$.
For $t<0$ they become dense around $h=0$ for $L\to\infty$, in response to the
discontinuity at the first-order transition. The LYZs in this limit are equally spaced with~\cite{Lee:1952ig}
\begin{align}
    h_{\rm LY}^{(1)}:h_{\rm LY}^{(2)}:h_{\rm LY}^{(3)}:\cdots=1:3:5:\cdots .
    \label{eq:LY1:3:5}
\end{align}
For $t>0$, on the other hand, reflecting the regularity of the free energy in the thermodynamic limit at $h=0$, the distribution of the LYZs for ${\rm Im}h>0$ terminates at a nonzero
imaginary value $h=h_{\rm LYES}(t)$, the Lee-Yang edge
singularity~\cite{Kortman:1971zz,Fisher:1978pf}. This yields
\begin{align}
    h_{\rm LY}^{(n)}(t,L)\to h_{\rm LYES}(t),
    \label{eq:LY->ES}
\end{align}
for fixed finite $n$.

Because $\tilde Z$ is a regular function~\cite{Lee:1952ig}, $\tilde h_{\rm LY}^{(n)}(\tilde t)$ is also regular around $\tilde t=0$ and can be Taylor expanded as
\begin{align}
  \tilde h_{\rm LY}^{(n)}(\tilde t\,)
  = i\bigl(X_n + Y_n\tilde t + \mathcal{O}(\tilde t^{\,2})\bigr),
  \label{eq:XY}
\end{align}
with real $X_n$ and $Y_n$.
Combining Eqs.~\eqref{eq:LYZ_FSS} and~\eqref{eq:XY}, the ratio of two LYZs at the same $L$ reads
\begin{align}
  R_{nm}(t,L)
  = \frac{h_{\rm LY}^{(n)}(t,L)}{h_{\rm LY}^{(m)}(t,L)}
  = r_{nm} + c_{nm}L^{y_t}t + \mathcal{O}(t^2),
  \label{eq:Rnm_Ising}
\end{align}
with $r_{nm}=X_n/X_m$ and $c_{nm}=r_{nm}(Y_n/X_n-Y_m/X_m)$.
At $t=0$, i.e.\ at the CP, the value of the LYZR, $R_{nm}(0,L)=r_{nm}$, is independent of $L$, while the slope grows as $L^{y_t}$.
The curves $R_{nm}(t,L)$ for different $L$ therefore intersect at $t=0$. In other words, the location of the CP is determined from the intersection point of the LYZR curves for different $L$. This property of the LYZR is similar to that of the Binder cumulant~\cite{Binder:1981sa}, and these quantities play complementary roles in the numerical search for a CP.
Since $r_{nm}=X_n/X_m$ is fixed by the scaling function $\tilde Z$
alone, it is a universal number that is specific to the universality class.
Its value for the three-dimensional $Z(2)$ universality class was determined in Ref.~\cite{Wada:2025jpsj} to be
\begin{align}
  r_{21} = 2.4158(37) ,
  \label{eq:rnm_ising}
\end{align}
for $(n,m)=(2,1)$.
Away from the CP, $R_{nm}$ behaves as
\begin{align}
  R_{nm}
  \xrightarrow[L\to\infty]{}
  \begin{cases}
    \frac{2n-1}{2m-1}, & t<0,\\
    1, & t>0,
  \end{cases}
  \label{eq:RnmLinf}
\end{align}
which follows from Eqs.~\eqref{eq:LY1:3:5} and~\eqref{eq:LY->ES}~\cite{Wada:2024qsk}.

\subsection{LYZR method in general systems}
\label{sec:lyzr_hqqcd}

Next, we extend the LYZR method to a CP in general systems~\cite{Wada:2024qsk}. We consider a system described by two thermodynamic parameters $\beta$ and $\lambda$, and assume that a CP exists in the $\beta$--$\lambda$ plane at $(\beta,\lambda)=(\beta_{\rm c},\lambda_{\rm c})$. In later sections, we identify these parameters with those in heavy-quark QCD, although the discussion in this subsection applies to general systems. We denote the partition function of this system in a cubic box of size $L^3$ by $Z(\beta,\lambda,LT)$, where, for later convenience, we use the aspect ratio $LT$ in place of $L$ as the third argument. 

Assuming that the CP belongs to the three-dimensional Ising universality class, the partition function near the CP can be written as
\begin{align}
  Z(\beta,\lambda,LT) = Z_{\rm reg}(\beta,\lambda,LT)\,
    Z_{\rm Ising}\bigl(\check t(\beta,\lambda),\check h(\beta,\lambda),LT\bigr),
  \label{eq:FSS_HQQCD}
\end{align}
where the Ising scaling fields are related to $\beta$ and $\lambda$ by the linear transformation
\begin{align}
  \begin{pmatrix}\check t\\ \check h\end{pmatrix}
  = \begin{pmatrix} a_{11} & a_{12}\\ a_{21} & a_{22}\end{pmatrix}
    \begin{pmatrix}\beta-\beta_{\rm c}\\ \lambda-\lambda_{\rm c}\end{pmatrix}
  \equiv A \begin{pmatrix}\delta\beta\\ \delta\lambda\end{pmatrix} ,
  \label{eq:A}
\end{align}
with $\delta\beta=\beta-\beta_{\rm c}$ and $\delta\lambda=\lambda-\lambda_{\rm c}$. 
$Z_{\rm reg}$ is the regular part, which is non-singular at the CP.
The $\check t$ axis, i.e.\ the line $\check h=0$, is parallel to the
first-order transition line at the CP.

Now, we consider zeros of $Z(\beta,\lambda,LT)$ in the complex $\lambda$ plane with real $\beta$. We denote them with
$\Im\lambda>0$ by $\lambda_{\rm LY}^{(n)}(\beta,LT)$, i.e.\ $Z(\beta,\lambda_{\rm LY}^{(n)}(\beta,LT),LT)=0$ for $\beta\in\mathbb{R}$, and refer to them as the LYZs in this system. Because of the mixing of variables in Eq.~\eqref{eq:A}, the LYZs $\lambda_{\rm LY}^{(n)}(\beta,LT)$ are no longer purely imaginary in general in this case~\cite{Wada:2024qsk}.

From Eqs.~\eqref{eq:FSS_HQQCD} and~\eqref{eq:FSS_Ising}, one obtains
\begin{align}
    &(LT)^{y_h} \check h\big(\beta,\lambda_{\rm LY}^{(n)}(\beta,LT)\big) 
    \notag \\
    &= \tilde{h}_{\rm LY}^{(n)}\big((LT)^{y_t}\check t(\beta, \lambda_{\rm LY}^{(n)}(\beta,LT)) \big),
    \label{eq:hxi}
\end{align}
which together with Eqs.~\eqref{eq:A} and~\eqref{eq:XY} leads to
\begin{align}
    &\lambda_{\rm LY}^{(n)}(\beta,LT)  
    \notag \\
    &= \lambda_{\rm c} + \frac{ iX_n - ( a_{21} (LT)^{y_h} -iY_n a_{11} (LT)^{y_t} )\delta\beta}{ a_{22} (LT)^{y_h} -iY_n a_{12}(LT)^{y_t} },
    \label{eq:xi_LY}
\end{align}
to first order in $\delta\beta$~\cite{Wada:2024qsk}.
Equation~\eqref{eq:xi_LY} leads to
\begin{align}
  \Re\lambda_{\rm LY}^{(n)}(\beta,LT)
  &= \lambda_{\rm c} - \frac{a_{21}}{a_{22}}\,\delta\beta
     - \frac{Y_n^2a_{12}\det A}{a_{22}^3}(LT)^{2\bar y}\,\delta\beta
  \nonumber \\ &\quad
     - \frac{X_nY_na_{12}}{a_{22}^2}(LT)^{y_t-2y_h} + \cdots,
  \label{eq:ReLYZ}
  \\
  \Im\lambda_{\rm LY}^{(n)}(\beta,LT)
  &= \frac{X_n}{a_{22}}(LT)^{-y_h}
     + \frac{Y_n\det A}{a_{22}^2}(LT)^{\bar y}\,\delta\beta
  \nonumber \\ &\quad
     + \cdots
  \label{eq:ImLYZ}
\end{align}
with $\bar y = y_t - y_h < 0$.

In Eq.~\eqref{eq:ReLYZ}, only the first two terms on the right-hand side survive for $LT\to\infty$. Comparison with Eq.~\eqref{eq:A} shows that the point
$(\beta,\Re\lambda_{\rm LY}^{(n)})$ lies on the line $\check h=0$, i.e.\ along the first-order transition line.
At $\beta = \beta_{\rm c}$ but finite $LT$, Eq.~\eqref{eq:ReLYZ} reads
\begin{align}
  \Re\lambda_{\rm LY}^{(n)}(\beta_{\rm c}, LT)
  = \lambda_{\rm c} + B_n\,(LT)^{y_t-2y_h} + \cdots,
  \label{eq:ReLYZ_crit}
\end{align}
with $B_n = -X_nY_na_{12}/a_{22}^2$.

Since the LYZs generally have nonzero real parts, we define the LYZRs in this system as 
\begin{align}
  \mathcal{R}_{nm}(\beta,LT)
  = \frac{\Im\lambda_{\rm LY}^{(n)}(\beta,LT)}
         {\Im\lambda_{\rm LY}^{(m)}(\beta,LT)}.
  \label{eq:LYZR}
\end{align}
Substituting Eq.~\eqref{eq:ImLYZ} into Eq.~\eqref{eq:LYZR}, one obtains~\cite{Wada:2024qsk}
\begin{align}
  \mathcal{R}_{nm}(\beta,LT)
  = &\bigl(r_{nm} + C_{nm}\,(LT)^{y_t}\,\delta\beta
    + \mathcal{O}(\delta\beta^2)\bigr)
    \notag \\
    &\times \bigl(1 + D_{nm}\,(LT)^{2\bar y}
    + \mathcal{O}((LT)^{4\bar y})\bigr),
  \label{eq:LYZR_expansion}
\end{align}
with~\footnote{Strictly speaking, the $\mathcal{O}(\tilde t^2)$ term
in Eq.~\eqref{eq:XY} also contributes to $D_{nm}$. However, it only modifies the value of
$D_{nm}$ and does not affect the following analysis.}
\begin{align}
  C_{nm} = c_{nm}\frac{\det A}{a_{22}},
  \qquad
  D_{nm} = -\bigl(Y_n^2 - Y_m^2\bigr)\frac{a_{12}^2}{a_{22}^2}.
  \label{eq:CD}
\end{align}
The first bracket has the same structure as Eq.~\eqref{eq:Rnm_Ising}.
In particular, the same $r_{nm}$ as in Eq.~\eqref{eq:Rnm_Ising} appears.
The second bracket contains the leading finite-size correction due to the mixing of variables, which vanishes for $a_{12}=0$. As $L\to\infty$, the second bracket approaches unity, which yields $\mathcal{R}_{nm}(\beta_{\rm c},LT)=r_{nm}$ in this limit, i.e.\ the LYZR $\mathcal{R}_{nm}(\beta,LT)$ for different $LT$ intersect at the CP, $\beta=\beta_{\rm c}$. The intersection value $r_{nm}$ is a universal constant characteristic of the universality class. It is not difficult to show that the behavior of $\mathcal{R}_{nm}(\beta,LT)$ away from the CP for $L\to\infty$ remains the same as in Eq.~\eqref{eq:RnmLinf}. 

The Binder-cumulant method for a CP in general system has been introduced in Ref.~\cite{Binder:1981sa}. In this prescription, the Binder cumulant behaves similarly to Eq.~\eqref{eq:LYZR_expansion} near a CP, while the term corresponding to $D_{nm}(LT)^{2\bar y}$ is proportional to $a_{12}(LT)^{\bar y}$~\cite{Jin:2017jjp,Cuteri:2020yke,Wada:2024qsk}, instead of $a_{12}^2(LT)^{2\bar y}$ in Eq.~\eqref{eq:LYZR_expansion}. Therefore, this term is suppressed more quickly for $L\to\infty$ in the LYZR than the Binder cumulant~\cite{Wada:2024qsk}.

For finite $L$, Eq.~\eqref{eq:FSS_Ising} receives subleading corrections from irrelevant operators. Incorporating their effects, Eq.~\eqref{eq:FSS_Ising} is modified as
\begin{align}
    &Z_{\rm Ising}(t,h,\lambda_1,\lambda_2,\cdots,L)
    \notag \\
    &=\tilde Z(L^{y_t}t,L^{y_h}h,L^{-\omega_1}\lambda_1,L^{-\omega_2}\lambda_2,\cdots),
\end{align}
where $\lambda_i$ and $-\omega_i$ ($i=1,2,\cdots$) are the irrelevant couplings and their scaling dimensions. The leading exponent in the three-dimensional $Z(2)$ universality class is estimated to be $\omega_1 = 0.8303(18)$~\cite{El-Showk:2014dwa}. Treating this term perturbatively, Eq.~\eqref{eq:LYZR_expansion} is modified as~\cite{Wada:2025jpsj}
\begin{align}
    \mathcal{R}_{nm}(\beta,LT) \to 
    \mathcal{R}_{nm}(\beta,LT) + E_{nm} (LT)^{-\omega_1} + \cdots,
    \label{eq:LYZR_irr}
\end{align}
with a coefficient $E_{nm}$ that is not constrained by universality.
Comparing the terms $D_{nm}(LT)^{2\bar y}$ and $E_{nm}(LT)^{-\omega_1}$ in Eqs.~\eqref{eq:LYZR_expansion} and~\eqref{eq:LYZR_irr}, which we refer to as the mixing and irrelevant terms in what follows, respectively, the former decays
more quickly with $LT$ than the latter, since $\omega_1 < 2|\bar y| \simeq 1.79$. However, the dominant term at accessible volumes depends on the coefficients $D_{nm}$ and $E_{nm}$. In Ref.~\cite{Wada:2025jpsj}, Eq.~\eqref{eq:LYZR_irr} is used to extrapolate
$\mathcal{R}_{21}$ to $LT\to\infty$, since the mixing term is absent in the Ising model. We also note that irrelevant operators with different scaling dimensions may arise in general systems due to the absence of reflection symmetry~\cite{Wada:2026qzt}.

In the following, we call the scaling relations obtained directly from  Eq.~\eqref{eq:FSS_Ising} the leading FSS relations, while the mixing and irrelevant terms are referred to as the finite-size corrections to FSS.
One can easily show that the effects of the irrelevant operators on Eq.~\eqref{eq:ReLYZ_crit} are subleading in the large $LT$ expansion.

\section{Simulation setup and analysis method}
\label{sec:setup}

In this section, after introducing the lattice action in Sec.~\ref{sec:action}, we describe the details of our numerical simulations in Secs.~\ref{sec:MC}--\ref{sec:reweighting}. The numerical determination of the LYZs is then discussed in Sec.~\ref{sec:lyz_reach}.

\subsection{Lattice QCD action and HPE}
\label{sec:action}

The four-dimensional lattice QCD action consists of the gauge and quark parts as $\hat S = \hat S_g + \hat S_q$. For the gauge part, we employ the standard Wilson-plaquette gauge action
\begin{align}
    \hat S_g(U) &= -6\Nsite\beta \hatP,
    \label{eq:Sg}
    \\
    \hatP(U) &= \frac{1}{6\Nc\Nsite} \sum_{x,\mu<\nu}
    \Re\, \trC \left[ U_{x,\mu} U_{x+\hat{\mu},\nu}
    U^\dagger_{x+\hat{\nu},\mu} U^\dagger_{x,\nu} \right],
    \label{eq:plaquette}
\end{align}
where $\beta = 6/g^2$ is the gauge coupling parameter,
$\Nsite = N_x^3 \times \Nt$ is the spacetime lattice volume with
spatial and temporal extents $N_x$ and $\Nt$, $U_{x,\mu}$ is the link
variable in the $\mu$ direction at lattice site $x$, $\trC$ denotes the trace
over color indices, and $\Nc = 3$ is the number of colors.
The prefactor in Eq.~\eqref{eq:plaquette} compensates the number of plaquettes, $6\Nsite$, and
the factor from the color trace, so that $\hatP \to 1$ in the weak-coupling limit
$U_{x,\mu}\to 1$.
For the quark action $S_q$, we employ the Wilson fermion action with $\Nf$
flavors,
\begin{align}
    & \hat S_q(U,\psi^{(1)},\bar\psi^{(1)},\cdots,\psi^{(N_{\rm f})},\bar\psi^{(N_{\rm f})}) 
    \nonumber \\ &\qquad = \sum_{f=1}^{N_{\rm f}} \sum_{x,y}
    \bar{\psi}_x^{(f)}\, \hat M_{x,y}(\kappa^{(f)})\, \psi_y^{(f)},
    \\
    & \hat M_{x,y}(\kappa^{(f)}) = \delta_{x,y} - \kappa^{(f)} \hat B_{x,y},
    \\
    & \hat B_{x,y} = \sum_{\mu=1}^{4}\bigl[
        (1-\gamma_\mu) U_{x,\mu}\delta_{y,x+\hat\mu}
    \nonumber \\ &\qquad\qquad
        +(1+\gamma_\mu) U^\dagger_{y,\mu}\delta_{y,x-\hat\mu}
    \bigr],
\end{align}
where $\kappa^{(f)} = 1/(2am^{(f)}+8)$ is the hopping parameter for the $f$-th flavor with the bare quark mass $m^{(f)}$. 
For simplicity, we consider the degenerate case,
\begin{align}
\kappa^{(1)}=\kappa^{(2)}=\cdots=\kappa^{(N_{\rm f})}=\kappa,
\end{align}
in the following, and denote $m=m^{(1)}=\cdots=m^{(N_{\rm f})}$.
Generalization to non-degenerate cases is straightforward.
The heavy-quark limit $m\to\infty$ corresponds to $\kappa\to0$.

Integrating out the fermion fields, the QCD partition function becomes
\begin{align}
    Z &= \int \mathcal{D}U\, e^{-\hat S_{\rm eff}},
    \label{eq:partition_function}
    \\
    \hat S_{\rm eff} &= \hat S_g - \Nf \ln\det \hat M(\kappa),
    \label{eq:Seff}
\end{align}
where $\det$ denotes the determinant over the color, spinor, and lattice-site indices.

One can expand $\ln\det \hat M(\kappa)$ around $\kappa=0$ as
\begin{align}
  \ln\det \hat M(\kappa) = -\sum_{n=1}^{\infty}\frac{1}{n}\Tr\bigl[\hat B^n\bigr]\kappa^n,
  \label{eq:HPE}
\end{align}
where $\Tr$ denotes the trace over all indices and we used $\ln\det \hat M(0)=0$.
We refer to this expansion as the HPE, in which the $n$th-order terms are represented by the products of $\hat{B}$ along closed trajectories of length $n$~\cite{Rothe:1992nt,Kiyohara:2021smr,Kitazawa:2026hpe}.

The $n$th-order terms in Eq.~\eqref{eq:HPE} are further decomposed into contributions from
trajectories without and with windings in the temporal direction,
which we refer to as the Wilson loops $\hat W(n)$ and the
Polyakov-loop-type (PLT) loops $\hat L(N_t,n)$, respectively~\cite{Kiyohara:2021smr,Ashikawa:2024njc},
\begin{align}
  -\frac{1}{n}\Tr\bigl[\hat B^n\bigr]
  = \Nsite\bigl(\hat W(n)+\hat L(N_t,n)\bigr),
  \label{eq:WLdef}
\end{align}
where $N_x$ is assumed to be sufficiently large so that the winding in the spatial directions does not occur. 
We set $\hat W(n)=\hat L(N_t,n)=0$ when no closed loop of length $n$ exists.
Thus $\hat W(n)=0$ for $n<4$ and for odd $n$, while $\hat L(N_t,n)=0$ for $n<N_t$ and for odd $n-N_t$.
The LO terms of the Wilson and PLT loops are
\begin{align}
  \hat W(4) &= W_0(4)\,\hatP,
  \\
  \hat L(N_t,N_t) &= L_0(N_t,N_t)\,\Re\hatOmega,
\end{align}
where $\hatOmega$ is the Polyakov loop
\begin{align}
  \hatOmega = \frac{1}{\Nc N_x^3}\sum_{\vec{x}}
  \trC\!\left[U_{\vec{x},4}\cdots U_{\vec{x}+(N_t-1)\hat{4},4}\right],
\end{align}
with the sum running over spatial indices~\footnote{Throughout this study, we define the LO and next-to-leading order (NLO) terms for Wilson and PLT loops separately. The power counting in $\kappa$ does not coincide for each type except for $N_t=4$.}.
The factors $W_0(n)$ and $L_0(N_t,n)$ are defined as the values of $\hat W(n)$ and $\hat L(N_t,n)$ in the weak-coupling limit.
At LO, they are $W_0(4)=96\Nc$ and
$L_0(N_t,N_t)=2^{N_t+2}\Nc/N_t$~\cite{Wakabayashi:2021eye,Ashikawa:2024njc}.
We note that $\hat W(n)$ and $\hat L(N_t,n)$ are real because they always contain pairs of trajectories with opposite orientations, which are complex conjugates of each other.

From Eqs.~\eqref{eq:HPE} and~\eqref{eq:WLdef}, the effective action $\hat S_{\rm eff}$ of Eq.~\eqref{eq:Seff} reads
\begin{align}
  \hat S_{\rm eff} = \hat S_g - \Nf\Nsite
  \sum_{n=1}^{\infty}\bigl(\hat W(n)+\hat L(N_t,n)\bigr)\kappa^n.
  \label{eq:SeffWL}
\end{align}

\subsection{Monte Carlo simulation}
\label{sec:MC}

To explore the LYZs in the heavy quark-mass region of QCD, we reanalyze the data set used in Ref.~\cite{Ashikawa:2024njc}.
In Ref.~\cite{Ashikawa:2024njc}, gauge configurations were generated by Monte Carlo simulations using the LO HPE action
\begin{align}
  \hat S_{\rm LO} 
  &=
  \hat S_g -\Nf\Nsite
  \bigl(\hat W(4)\kappa^4 + \hat L(N_t,N_t)\kappa^{N_t}\bigr)
  \notag \\
  &=  -6\Nsite\beta^*\hatP - \lambda N_x^3\,\Re\hatOmega,
  \label{eq:SgLO}
\end{align}
with 
\begin{align}
  \beta^* = \beta + 16N_{\rm f}\Nc\kappa^4,
  &&
  \lambda = 2^{N_t+2}N_{\rm f}\Nc\kappa^{N_t}.
  \label{eq:betastar}
\end{align}

The effects of higher-order terms beyond LO are then taken into account by reweighting according to the following strategy. 
First, the NLO terms, $\hat W(6)$ and $\hat L(N_t,N_t+2)$, are evaluated exactly on every gauge configuration. 
This allows one to incorporate the effects of the NLO terms exactly in the measurement by reweighting, which will be discussed in Sec.~\ref{sec:reweighting}. 
Next, we effectively take into account the yet higher-order terms according to the method proposed in Ref.~\cite{Wakabayashi:2021eye}~\footnote{Recently, efficient algorithms to evaluate the higher-order terms in HPE exactly have been developed in Ref.~\cite{Kitazawa:2026hpe}. Since we reanalyze the data set in Ref.~\cite{Ashikawa:2024njc}, however, we do not use these algorithms.}.  In this method, we use the fact that the higher-order terms beyond NLO are strongly correlated with $\hat W(6)$ and $\hat L(N_t,N_t+2)$. Using these correlations one can approximately express them as~\cite{Wakabayashi:2021eye}
\begin{align}
  \frac{\hat W(n)}{W_0(n)} &\simeq \tilde d_n\frac{\hat W(6)}{W_0(6)}
    + \tilde f_n && (n\ge8),
  \label{eq:WW}
  \\
  \frac{\hat L(N_t,n)}{L_0(N_t,n)} &\simeq \tilde c_n
    \frac{\hat L(N_t,N_t+2)}{L_0(N_t,N_t+2)}
    && (n\ge N_t+4),
  \label{eq:LL}
\end{align}
configuration by configuration up to moderate values of $n$, with parameters
$\tilde d_n$, $\tilde f_n$, and $\tilde c_n$ common to all
configurations.
Using Eqs.~\eqref{eq:WW} and~\eqref{eq:LL}, $\hat S_{\rm eff}$ is approximated by
\begin{align}
  \hat S_{\rm NLOeff} &= \hat S_{\rm LO} 
  -\Nf\Nsite\bigg(\gamma \frac{\hat W(6)}{W_0(6)}
    + \xi\,\frac{\hat L(N_t,N_t+2)}{L_0(N_t,N_t+2)} \bigg),
  \label{eq:SeffNLO}
\end{align}
with
\begin{align}    
  \gamma = \sum_{n=6}^{n_{\rm W}}\tilde d_n W_0(n)\kappa^n,
  &\quad
  \xi = \!\!\sum_{n=N_t+2}^{n_{\rm L}}\!\!\tilde c_n L_0(N_t,n)\kappa^n,
  \label{eq:gammaxi}
\end{align}
and $\tilde d_6=\tilde c_{N_t+2}=1$, where $n_{\rm W}$ and $n_{\rm L}$ are the truncation orders.
The correlations in Eqs.~\eqref{eq:WW} and~\eqref{eq:LL} become weaker for larger $n$. However, Refs.~\cite{Ashikawa:2024njc,Wakabayashi:2021eye} found that the truncation errors in $\gamma$ and $\xi$ of Eq.~\eqref{eq:gammaxi} are significantly below the statistical errors of $\hat S_{\rm NLOeff}$ already at $(n_{\rm W},n_{\rm L})=(10,14)$ near the heavy-quark CP at $N_t=6$. Thus, Eq.~\eqref{eq:SeffNLO} gives a good approximation for $\hat S_{\rm eff}$ with these $n_{\rm W}$ and $n_{\rm L}$.
In the present study, we employ $\hat S_{\rm NLOeff}$ with the same truncation orders and the coefficients $\tilde d_n$ and $\tilde c_n$ used in Ref.~\cite{Ashikawa:2024njc}.

\subsection{Simulation parameters}
\label{sec:ensembles}

In Ref.~\cite{Ashikawa:2024njc}, gauge configurations for the LO action $\hat S_{\rm LO}$ were generated at several parameter sets $(\beta^*,\lambda)$ near the CP.
The temporal extent is fixed to $N_t=6$, while the aspect ratios are varied, with $LT = N_x/N_t = 6, 7, 8, 9, 10, 12, 15$, and $18$.

The gauge fields are generated and updated by the pseudo-heat-bath (PHB) algorithm combined with over-relaxation
(OR) at a cost comparable to that of the pure
gauge theory~\cite{Kiyohara:2021smr,Ashikawa:2024njc}. This is a key feature of this method that enables the large spatial-volume simulations.
Each PHB step is followed by five OR steps.
On each configuration, the LO and NLO terms in the HPE, $\hat W(4)$, $\hat W(6)$, $\hat L(6,6)$, and $\hat L(6,8)$ have been measured and stored, from which all the quantities needed for the subsequent analyses can be constructed. 

For each $LT$, configurations are generated at $N_{\rm sp}=4$--$6$ values of
$(\beta^*, \lambda)$. See Ref.~\cite{Ashikawa:2024njc} for further details. Observables are measured every $5$ update sets for $LT \le 10$,
every $20$ sets for $LT = 12, 15$, and every $40$ sets for $LT = 18$.
The number of measurements at each simulation point is $5\times10^5$ for $LT = 6, 7$, $10^6$ for $LT = 8$--$12$, $1.5\times10^6$ for $LT = 15$, and $8\times10^5$ for $LT = 18$.

Statistical errors are estimated using the jackknife method with 20 bins. The bin size is significantly larger than the autocorrelation length at all simulation points~\cite{Ashikawa:2024njc}.

\subsection{Multipoint reweighting}
\label{sec:reweighting}

To find LYZs, we evaluate the partition function $Z(\beta,\lambda,LT)$ as a continuous function of $\beta$ and $\lambda$ while incorporating the effects of the higher-order terms in the HPE.
We realize this analysis by the multipoint reweighting method~\cite{Ferrenberg:1989ui} as described below.

Let us denote the simulation points at which the configurations are generated for each $LT$ as $\{(\tilde\beta^*_i,\tilde\lambda_i)\}_{i=1,\dots,N_{\rm sp}}$.
We also denote the number of configurations at the $i$th simulation point as $N_i$. Using these simulation results, the partition function at a target parameter set $(\beta,\lambda)$ is written as
\begin{align}
    Z(\beta,\lambda,LT) 
    &= \int \mathcal DU e^{-\hat S_{\rm NLOeff}}
    \notag \\
    &= \sum_{i=1}^{N_{\rm sp}} \int \mathcal DU \hat w_i e^{-\hat S_{\rm NLOeff}+\hat S_{\rm LO}^{(i)}} e^{-\hat S_{\rm LO}^{(i)}}
    \notag \\
    &= \sum_{i=1}^{N_{\rm sp}} Z_i^{\rm LO} \langle \hat w_i e^{-\hat S_{\rm NLOeff}+\hat S_{\rm LO}^{(i)}} \rangle_i^{\rm LO},
    \label{eq:Zmult}
\end{align}
for an arbitrary set of weight functions $\hat w_i=\hat w_i(U)$ satisfying $\sum_{i=1}^{N_{\rm sp}} \hat w_i =1$, where $\langle\,\hat O\rangle^{\rm LO}_i=\int \mathcal DU \hat O e^{-\hat S^{(i)}_{\rm LO}}/Z_i^{\rm LO}$
denotes the expectation value at the $i$th simulation point with $\hat S^{(i)}_{\rm LO}=\hat S_{\rm LO}(\tilde\beta^*_i,\tilde\lambda_i)$ and $Z_i^{\rm LO}=\int \mathcal DU e^{-\hat S^{(i)}_{\rm LO}}$. By choosing~\cite{Ferrenberg:1989ui} 
\begin{align}
    \hat w_i = \frac{N_i}{Z_i^{\rm LO}}  e^{-\hat S^{(i)}_{\rm LO}} \mathcal{\hat N}^{-1},
    &&
    \mathcal{\hat N} = \sum_{i=1}^{N_{\rm sp}} \frac{N_i}{Z_i^{\rm LO}}  e^{-\hat S^{(i)}_{\rm LO}} ,
\end{align}
Eq.~\eqref{eq:Zmult} is transformed as
\begin{align}
  Z(\beta,\lambda,LT) = \sum_{i=1}^{N_{\rm sp}} N_i
    \langle e^{-\hat S_{\rm NLOeff}(\beta,\lambda) }\mathcal{\hat N}^{-1} \rangle_i^{\rm LO} ,
  \label{eq:Zdef}
\end{align}
where the normalization factor $\mathcal{\hat N}$ does not depend on the target parameters $\beta$ and $\lambda$, and the partition functions $Z_k^{\rm LO}$ must satisfy the self-consistency conditions
\begin{align}
    Z_i^{\rm LO} = \sum_{k=1}^{N_{\rm sp}}  N_k \langle e^{-\hat S_{\rm LO}^{(i)}} \mathcal{\hat N}^{-1} \rangle_k^{\rm LO}
    && (i=1,\dots,N_{\rm sp}).
    \label{eq:SC}
\end{align}

Equations~\eqref{eq:SC} determine only the ratios of $Z_i^{\rm LO}$. Consequently, Eq.~\eqref{eq:Zdef}, with a solution of Eq.~\eqref{eq:SC} for $Z_i^{\rm LO}$, is equal to the partition function up to a nonzero factor that is independent of $\beta$ and $\lambda$. Since this ambiguity does not affect the location of zeros of $Z(\beta,\lambda,LT)$, in what follows we use Eq.~\eqref{eq:Zdef} as the partition function and search for its zeros.

Practical numerical evaluation of Eqs.~\eqref{eq:Zdef} and~\eqref{eq:SC} requires special care with the floating-point arithmetic, because $|\hat S_{\rm NLOeff}|$ and $|\hat S_{\rm LO}|$ can take large values so that $e^{-\hat S_{\rm NLOeff}}$ and $e^{-\hat S_{\rm LO}}$ can easily exceed the representable range of floating-point numbers especially for large $LT$. To avoid it, we introduce the free energy $f_i=-\ln Z_i^{\rm LO}$ and rewrite Eq.~\eqref{eq:SC} as
\begin{align}
    1 = \sum_{k=1}^{N_{\rm sp}} N_k \bigg\langle \bigg[ \sum_{j=1}^{N_{\rm sp}} N_j e^{-\hat S_{\rm LO}^{(j)}+\hat S_{\rm LO}^{(i)}+f_j-f_i} \bigg]^{-1}
  \bigg\rangle^{\rm LO}_k .
  \label{eq:SC2}
\end{align}
We then solve Eq.~\eqref{eq:SC2} for $f_i$. Since the absolute value of the difference, $-\hat S_{\rm LO}^{(j)}+\hat S_{\rm LO}^{(i)}$, typically remains moderate, evaluating the difference before exponentiation is crucial to avoid overflow.
As Eq.~\eqref{eq:SC2} is invariant under a common shift of all the $f_i$, we set, for example, $f_1=0$ and obtain $f_2,\dots,f_{N_{\rm sp}}$ as the solution. 
The set of equations in Eq.~\eqref{eq:SC2} depends only on the simulation points and is independent of the target parameters. 
Therefore, once $f_i$ are obtained, they can be used for every target parameter set $(\beta,\lambda)$.

To avoid overflow in the evaluation of Eq.~\eqref{eq:Zdef}, we numerically calculate
\begin{align}
    \ln \mathcal{\hat N} = -\hat S_{\rm LO}^{(1)} + f_1 + \ln \sum_{i=1}^{N_{\rm sp}} N_i e^{-\hat S_{\rm LO}^{(i)}+\hat S_{\rm LO}^{(1)}+f_i-f_1 }.
    \label{eq:lnN}
\end{align}
and the average of $-\hat S_{\rm NLOeff} - \ln \mathcal{\hat N}$,
\begin{align}
  \frac{\sum_{i=1}^{N_{\rm sp}}
      N_i \langle -\hat S_{\rm NLOeff} - \ln \mathcal{\hat N} \rangle^{\rm LO}
        _i}
    {\sum_{i=1}^{N_{\rm sp}} N_i}.
  \label{eq:lnGbar}
\end{align}
We then subtract Eq.~\eqref{eq:lnGbar} from the exponent in Eq.~\eqref{eq:Zdef} before exponentiation. Although this procedure introduces an overall nonzero constant factor in Eq.~\eqref{eq:Zdef}, it does not affect the zeros of $Z(\beta,\lambda,LT)$. Since Eq.~\eqref{eq:lnN} is independent of the target parameters, $\ln \mathcal{\hat N}$ needs to be evaluated only once and can be used for all physical parameters.

\begin{figure*}[t]
  \centering
  \includegraphics[width=\textwidth]{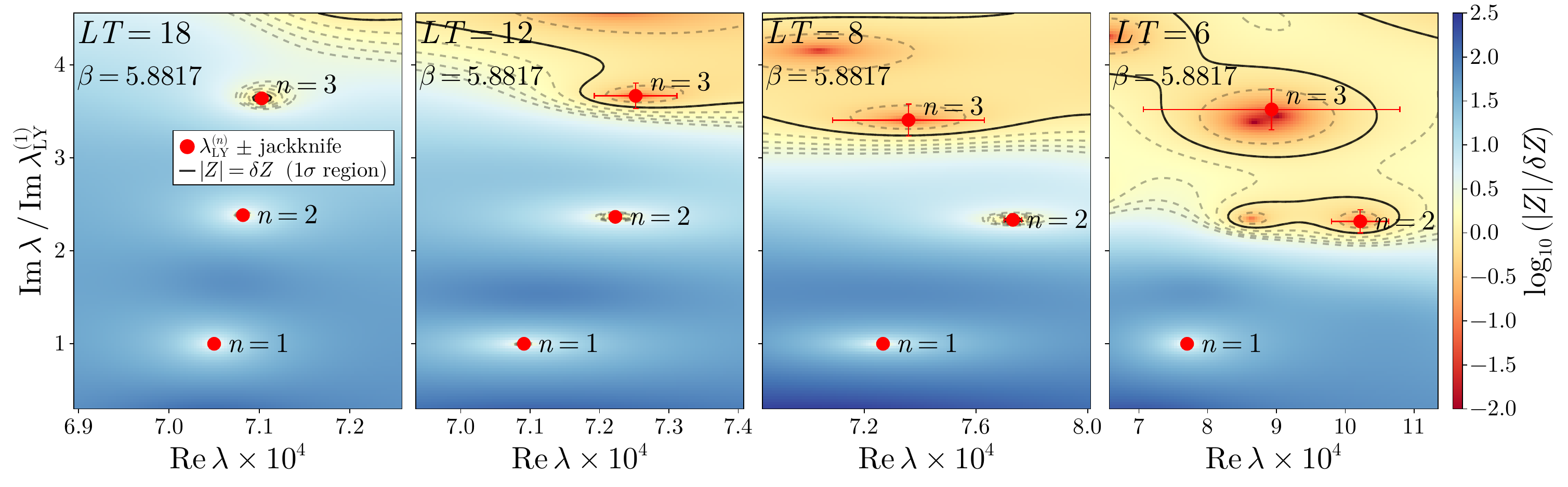}
  \caption{Signal-to-noise ratio $|Z|/\delta Z$ in the complex $\lambda$ plane at $\beta=5.8817$ for $LT=18$, $12$, $8$, and $6$ from left to right. In each panel, $\Im\lambda$ is normalized by $\Im\lambda_{\rm LY}^{(1)}$. The red markers indicate the LYZs, with error bars representing their jackknife errors. The solid curves indicate the contours $|Z|/\delta Z=1$, outside which the signal exceeds the statistical error.
  }
  \label{fig:noise}
\end{figure*}

\subsection{Partition function and LYZs}
\label{sec:lyz_reach}

In the present study, we identify zeros of the partition function $Z(\beta,\lambda,LT)$ for complex $\lambda = \lambda_{\rm R} + i\lambda_{\rm I}$ and real $\beta$ as the LYZs.
Note that a complex $\lambda$ leads to complex $\kappa$, and renders $\beta^*$, $\gamma$ and $\xi$ complex even for real $\beta$.

For each $\beta$, we first evaluate Eq.~\eqref{eq:Zdef} on a grid of complex $\lambda$ to locate the zeros approximately. The range of the grid should be sufficiently wide to cover multiple LYZs, while the mesh should be sufficiently fine to identify each LYZ. We then solve the simultaneous equations $\Re Z = \Im Z = 0$
in the $(\lambda_{\rm R},\lambda_{\rm I})$ plane numerically~\cite{Ejiri:2005ts,Wada:2024qsk}, starting from the approximate zeros.
The search is repeated for each of the $20$ jackknife samples from the same starting points, which allows us to estimate the jackknife errors of the LYZs.

To illustrate how this procedure works in practice, we show in Fig.~\ref{fig:noise} the signal-to-noise ratio of $|Z|$, i.e.\ $|Z|/\delta Z$, where $\delta Z$ denotes the statistical error of $|Z|$, in the complex $\lambda$ plane at $\beta = 5.8817$. This $\beta$ lies in the vicinity of the CP, as discussed in Sec.~\ref{sec:results}. The results for $LT = 18$, $12$, $8$, and $6$ are shown from left to right. In each panel, the vertical axis shows $\lambda_{\rm I}$ normalized by the value at the first LYZ, $\Im\lambda_{\rm LY}^{(1)}$.
The color represents $|Z|/\delta Z$ as depicted by the color scale on the right, and the solid contour indicates $|Z| = \delta Z$. The red markers with error bars indicate the LYZs obtained by solving $\Re Z = \Im Z = 0$. 

To make a reliable determination of the location of a LYZ, the zero should be surrounded by a region with sufficiently large $|Z|/\delta Z$.
From Fig.~\ref{fig:noise}, we observe that the first LYZ satisfies this condition in all panels. We also find that the second LYZ satisfies the condition for $LT\ge8$, whereas the third LYZ does so only for $LT\ge15$ in our simulations.
The sizes of the statistical errors of these reliable LYZs are comparable to the size of the region enclosed by the contour of $|Z|/\delta Z = 1$ around each zero, as expected from their definitions. 
In the following analyses, we concentrate on $\mathcal{R}_{21}$ for $LT \ge 8$, where the second LYZ can be determined reliably.



\section{Results}
\label{sec:results}


\subsection{LYZs and LYZR}
\label{sec:lyz_det}

\begin{figure*}[t]
  \centering
  \includegraphics[width=0.48\textwidth]{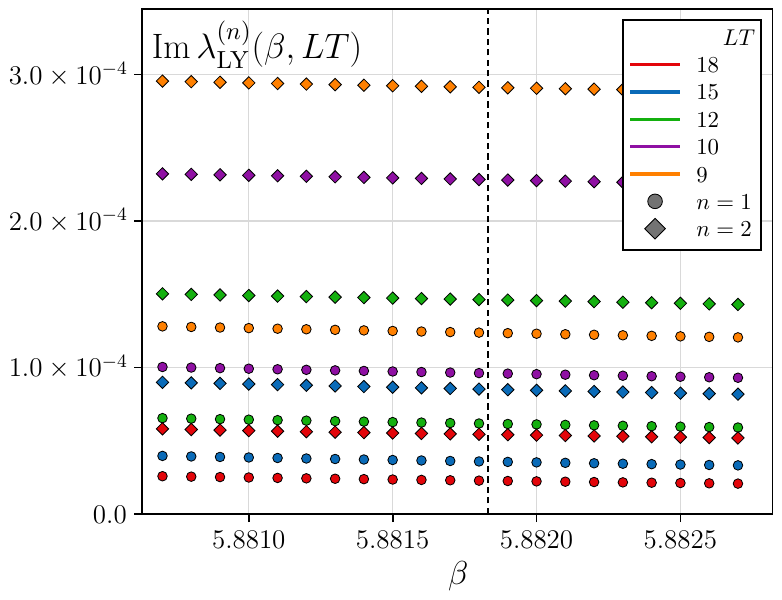}
  \hfill
  \includegraphics[width=0.48\textwidth]{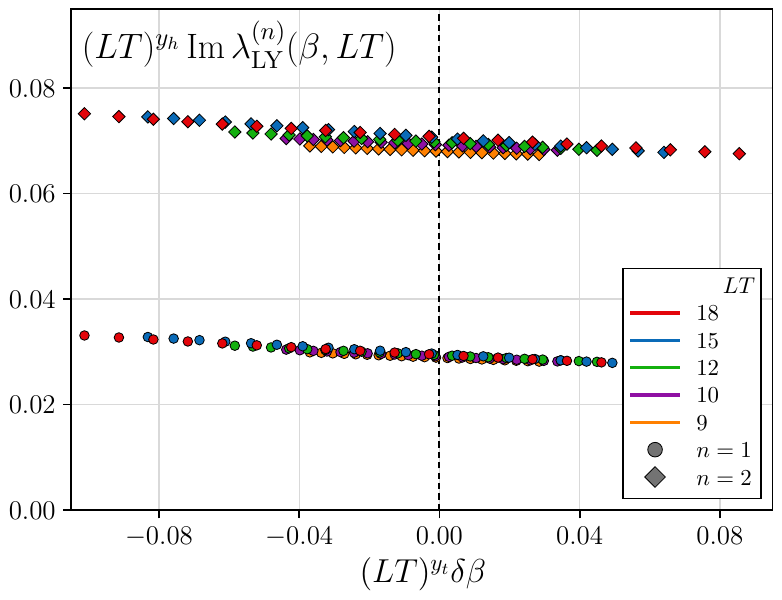}
  \caption{Imaginary parts of the LYZs, $\Im\lambda_{\rm LY}^{(n)}(\beta,LT)$, for $n=1$ (circles) and $2$ (diamonds). In the left panel, they are shown as functions of $\beta$, while the right panel shows the same results with rescaled variables in accordance with Eq.~\eqref{eq:LYZ_FSS}.   
  The statistical errors are smaller than the symbols. The vertical dashed lines mark the critical coupling $\beta=\beta_{\rm c}$ given in Eq.~\eqref{eq:betac}.}
  \label{fig:lyz}
\end{figure*}

The left panel of Fig.~\ref{fig:lyz} shows the imaginary parts of the
first and second LYZs, $\Im\lambda_{\rm LY}^{(1)}$ (circles) and $\Im\lambda_{\rm LY}^{(2)}$ (diamonds), as functions of $\beta$ for
$LT = 9$--$18$.
Different colors correspond to different values of $LT$, and the dashed vertical line marks the critical value $\beta_{\rm c}=5.88183$, which will be determined in the next subsection. The statistical errors are smaller than the symbols. The panel shows that $\Im\lambda_{\rm LY}^{(n)}(\beta,LT)$ decreases with increasing $LT$ and behaves almost linearly as a function of $\beta$ within the narrow range scanned here,
$|\beta-\beta_{\rm c}| \lesssim 10^{-3}$.

To test the FSS relation in Eq.~\eqref{eq:LYZ_FSS}, in the right panel of Fig.~\ref{fig:lyz} we show the same results using the rescaled variables $(LT)^{y_h}\Im\lambda_{\rm LY}^{(n)}(\beta,LT)$ and $(LT)^{y_t}\delta\beta$ with the scaling dimensions given in Eq.~\eqref{eq:ytyh} and $\beta_{\rm c} = 5.88183$. The rescaled LYZs for different $LT$ fall almost on top of one another, which confirms the leading FSS behavior of the LYZs in Eq.~\eqref{eq:LYZ_FSS}, while finite-size corrections are also visible, especially for $n=2$.

\begin{figure}[t]
  \centering
  \includegraphics[width=\columnwidth]{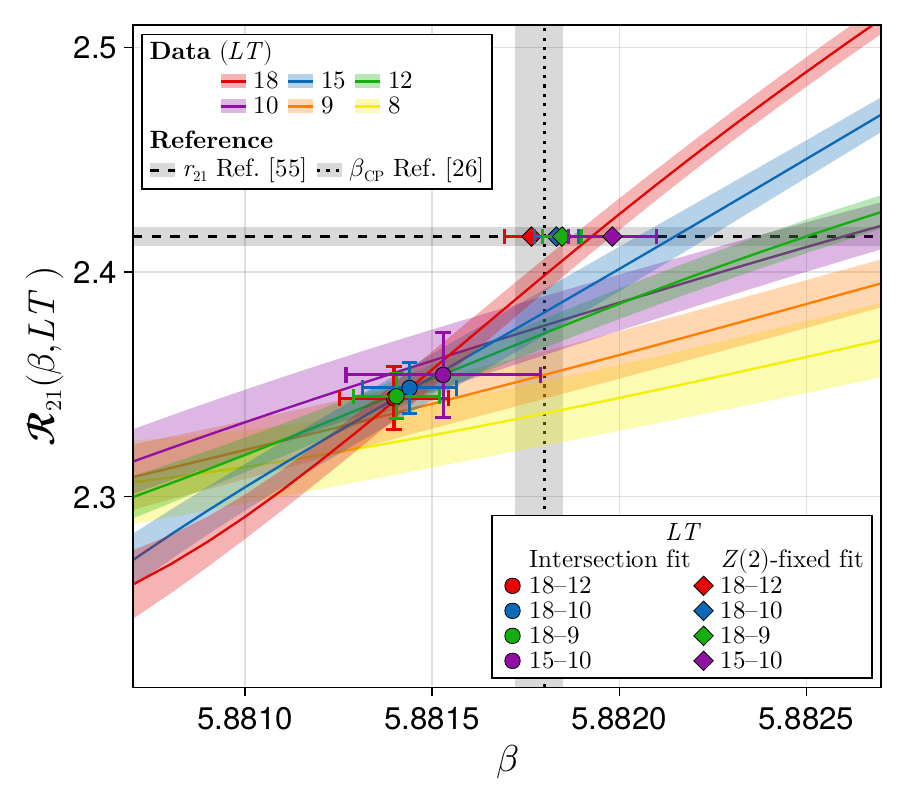}
  \caption{$\beta$ dependence of $\mathcal{R}_{21}(\beta,LT)$ for
    $LT = 8$--$18$ with statistical errors shown by shaded bands. 
    The circle and diamond symbols represent the fit results obtained from the intersection fit~\eqref{eq:fitA}  and the $Z(2)$-fixed fit \eqref{eq:fitB}, respectively, for four ranges of $LT$.
    The horizontal dashed line shows the value of Eq.~\eqref{eq:rnm_ising}, and the vertical
    dotted line indicates $\beta_{\rm c}$ determined in     Ref.~\cite{Ashikawa:2024njc} by the Binder-cumulant method.}
  \label{fig:lyzr}
\end{figure}

Figure~\ref{fig:lyzr} shows the LYZR $\mathcal{R}_{21}(\beta,LT)$ constructed from the first and second LYZs in Fig.~\ref{fig:lyz} for various $LT$.
The shaded bands indicate the corresponding statistical errors. The horizontal dashed line indicates the value of $r_{21}$ in Eq.~\eqref{eq:rnm_ising},
and the vertical dotted line indicates the value of $\beta_{\rm c}$ obtained by the Binder-cumulant method~\cite{Ashikawa:2024njc}.
We observe that the LYZR $\mathcal{R}_{21}(\beta,LT)$ becomes steeper with increasing $LT$, and they intersect one another in a small region around $\beta=5.8814$ at the value of $\mathcal{R}_{21}(\beta,LT)$ close to the universal value given in  Eq.~\eqref{eq:rnm_ising}. However, the intersection points for various $LT$ do not exactly coincide, and the values of $\mathcal{R}_{21}(\beta,LT)$ at the intersection points clearly deviate from Eq.~\eqref{eq:rnm_ising}. These deviations are attributed to the finite-size corrections in Eq.~\eqref{eq:LYZR_expansion} or Eq.~\eqref{eq:LYZR_irr}.

\subsection{Intersection analysis}
\label{sec:R21}

To extract the value of $\beta_{\rm c}$ from $\mathcal{R}_{21}(\beta,LT)$ in Fig.~\ref{fig:lyzr}, we perform two types of fits~\cite{Ashikawa:2024njc}. 
First, motivated by the leading FSS behavior~\eqref{eq:Rnm_Ising}, we fit the data with an ansatz
\begin{align}
  \mathcal{R}_{21}(\beta, LT)
  = r_{21} + C(\beta-\beta_{\rm c})(LT)^{y_t} ,
  \label{eq:fitA}
\end{align}
where $r_{21}$, $C$, $\beta_{\rm c}$, and $y_t$ are the fit parameters. We refer to the fit using Eq.~\eqref{eq:fitA} as the {\it intersection} fit.
Second, to incorporate the leading finite-size correction to Eq.~\eqref{eq:fitA}, we consider 
\begin{align}
  \mathcal{R}_{21}(\beta, LT)
  = &\bigl(r_{21} + C(\beta-\beta_{\rm c})(LT)^{y_t}\bigr)
    \bigl(1 + D(LT)^\zeta \bigr) .
  \label{eq:fitB}
\end{align}
Equation~\eqref{eq:fitB} has six parameters, 
$r_{21}$, $C$, $\beta_{\rm c}$, $y_t$, $D$ and $\zeta$. The term proportional to $D$ represents the finite-size correction, which originates either from the mixing of variables, $D_{nm}(LT)^{2\bar y}$ in Eq.~\eqref{eq:LYZR_expansion}, or from irrelevant operators, $E_{nm}(LT)^{-\omega_1}$ in Eq.~\eqref{eq:LYZR_irr}. However, we found that the six-parameter fit is unstable, giving large statistical errors on the fit results. We thus fix $r_{21}$ and $y_t$ to the Ising values, Eqs.~\eqref{eq:rnm_ising} and~\eqref{eq:ytyh}. Since the fit remains unstable, we further fix $\zeta$ to either $2\bar y$ or $-\omega_1$, and perform a three-parameter fit. We take the fit result with $\zeta=2\bar y$ as the central value, and use the difference between the two results to estimate the systematic uncertainty. We refer to this fit as the {\it $Z(2)$-fixed} fit. 

\begin{table*}[t]
  \centering
  \caption{Fit results for $r_{21}$, $\beta_{\rm c}$ , $y_t$, together with $\chi^2/{\rm dof}$, obtained from the intersection (Eq.~\eqref{eq:fitA}) and $Z(2)$-fixed (Eq.~\eqref{eq:fitB}) fits to the LYZR $\mathcal{R}_{21}(\beta,LT)$ for various ranges of $LT$. The first error is the statistical uncertainty. The second one is the systematic errors from the choice of the three $\beta$ values. For $Z(2)$-fixed fits, the third error is the systematic one associated with the uncertainty of $\zeta$. The values of $r_{21}$ and $y_t$ are not shown in the $Z(2)$-fixed fits because they are fixed to the universal values.}
  \label{tab:lyzr_fit}
  \newcommand{\Dcol}[1]{}
  \begin{ruledtabular}
  \begin{tabular}{llllll}
    Method & $LT$ & $r_{21}$ & $\beta_{\rm c}$ & $y_t$ \Dcol{$D_{21}$} & $\chi^2/{\rm dof}$ \\
    \hline
    \multirow{4}{*}{intersection} & $18,15,12$ & $2.344(14)(7)$ & $5.88140(15)(9)$ & $1.77(24)(13)$ \Dcol{--} & $0.132$ \\
     & $18$--$10$ & $2.348(11)(6)$ & $5.88144(13)(8)$ & $1.68(20)(10)$ \Dcol{--} & $0.251$ \\
     & $18$--$9$  & $2.345(10)(5)$ & $5.88140(12)(7)$ & $1.65(17)(9)$ \Dcol{--} & $0.239$ \\
     & $15,12,10$ & $2.354(19)(4)$ & $5.88153(26)(3)$ & $1.6(4)(2)$ \Dcol{--} & $0.338$ \\
    \hline
    \multirow{4}{*}{$Z(2)$-fixed} & $18,15,12$ & -- & $5.88176(7)(2)({}^{+0}_{-14})$      & -- \Dcol{$-1.73(19)$} & $0.242$ \\
     & $18$--$10$ & -- & $5.88183(6)(2)({}^{+0}_{-14})$      & -- \Dcol{$-1.34(11)$} & $0.534$ \\
     & $18$--$9$  & -- & $5.88185(5)(3)({}^{+0}_{-16})$      & -- \Dcol{$-1.26(4)$}  & $0.449$ \\
     & $15,12,10$ & -- & $5.88198(12)(1)({}^{+0}_{-16})$  & -- \Dcol{$-1.03(14)$} & $0.409$ \\
  \end{tabular}
  \end{ruledtabular}
\end{table*}

In both fits, we select three $\beta$ values $\beta=5.8810,5.8817,5.8824$, and perform correlated fits to $\mathcal{R}_{21}(\beta, LT)$ at these points for various $LT$. The values of $\mathcal{R}_{21}(\beta, LT)$ at different $\beta$ are correlated with one another, since they are obtained from the same set of gauge configurations using multipoint reweighting. The three $\beta$ values are chosen to be sufficiently separated to suppress the correlations while remaining close to the critical value. To investigate the dependence of the fit results on the choice of the three $\beta$ values, we vary them independently within the intervals $\beta=[5.8807,5.8813]$, $[5.8814,5.8820]$, and $[5.8821,5.8827]$, respectively, and repeat the fits. The resulting variation is included in the systematic uncertainty.

In Fig.~\ref{fig:lyzr}, we show the fit results for $(\beta_{\rm c},r_{21})$ obtained from the intersection and $Z(2)$-fixed fits by the circles and diamond markers, respectively, for four ranges of $LT$. Their numerical values are summarized in Table~\ref{tab:lyzr_fit}, where the first error is statistical. The second error is the systematic uncertainty from the choice of the three $\beta$ values used for the fits. For the $Z(2)$-fixed fit, the third error represents the systematic error associated with the choice of $\zeta$. The values of $\chi^2/{\rm dof}$ shown in the table are all below unity, suggesting that the simulation results are well described by the fit ans\"atze. However, the value of $r_{21}$ obtained from the intersection fit is inconsistent with the universal value~\eqref{eq:rnm_ising} for all choices of $LT$, indicating non-negligible finite-size corrections even for $LT\ge12$, while the value of $y_t$ is consistent with Eq.~\eqref{eq:ytyh}. Based on these results, we employ the result of the $Z(2)$-fixed fit with $LT = 18$--$10$ as our final estimate of $\beta_{\rm c}$:
\begin{align}
  \beta_{\rm c} = 5.88183(6)(2)(7)({}^{+0}_{-14}).
  \label{eq:betac}
\end{align}
The first error is statistical, and the second through fourth are the systematic errors from the choice of the three $\beta$ values, the range of $LT$, and the choice of $\zeta$, respectively. The third error is estimated by varying the minimum $LT$ included in the fit while keeping the maximum fixed at $LT=18$.

\begin{figure}[t]
  \centering
  \includegraphics[width=\columnwidth]{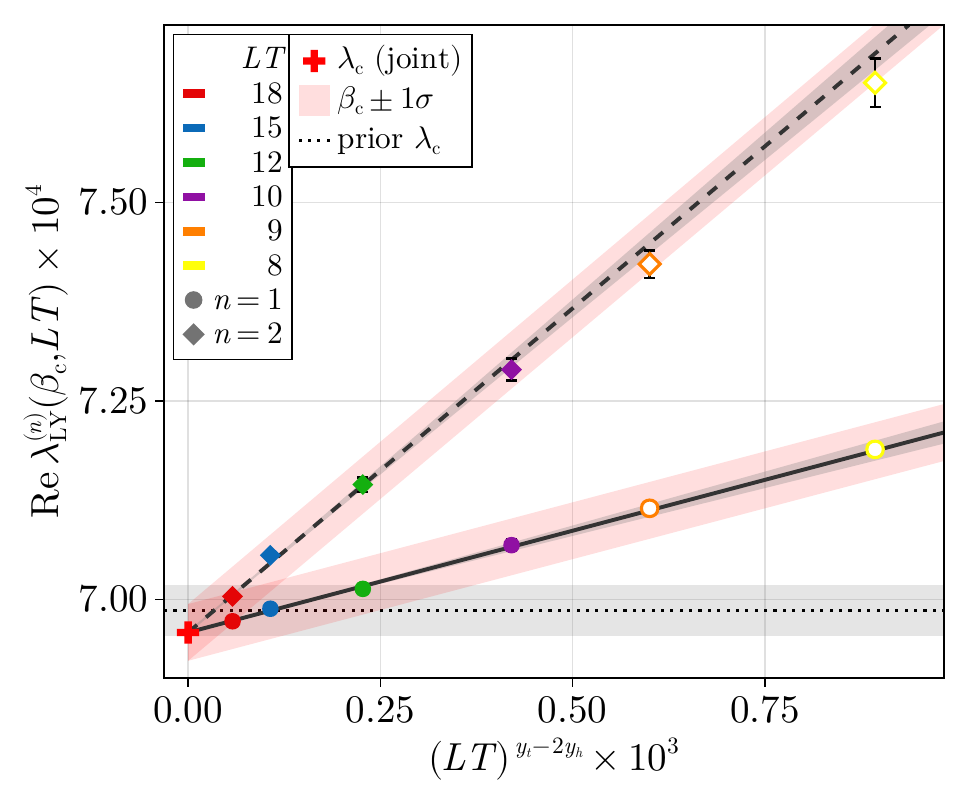}
  \caption{$\Re\lambda_{\rm LY}^{(n)}(\beta_{\rm c},LT)$ against
    $(LT)^{y_t-2y_h}$ at the $\beta_{\rm c}$ of
    Eq.~\eqref{eq:betac}.
    The color of a symbol indicates $LT$ and its shape indicates $n$,
    circles for $n=1$ and diamonds for $n=2$, filled for the volumes
    entering the fit and open for $LT = 9$ and $8$.
    The solid and dashed lines are the joint fit of
    Eq.~\eqref{eq:ReLYZ_crit} to $n=1$ and $n=2$, the shaded bands
    being its error and the variation of $\beta_{\rm c}$ within its
    statistical error, the cross at the origin is the resulting
    $\lambda_{\rm c}$, and the dotted line is the $\lambda_{\rm c}$ of
    Ref.~\cite{Ashikawa:2024njc}.}
  \label{fig:lambdac}
\end{figure}

Next, we estimate $\lambda_{\rm c}$ using Eq.~\eqref{eq:ReLYZ_crit}. In Fig.~\ref{fig:lambdac}, 
we plot $\Re\lambda_{\rm LY}^{(n)}(\beta_{\rm c},LT)$ at the value of $\beta_{\rm c}$ given in Eq.~\eqref{eq:betac} for $n=1$ (circles) and $2$ (diamonds). The horizontal axis is taken to be $(LT)^{y_t-2y_h}$ so that the finite-size correction in Eq.~\eqref{eq:ReLYZ_crit} becomes a straight line in the plot. The horizontal dotted line shows the value of $\lambda_{\rm c}$ obtained from the Binder-cumulant analysis in Ref.~\cite{Ashikawa:2024njc}. The figure shows that both $\Re\lambda_{\rm LY}^{(1)}$ and $\Re\lambda_{\rm LY}^{(2)}$ exhibit a linear dependence on $(LT)^{y_t-2y_h}$ for $LT = 18$--$8$, and extrapolate to nearly the same value as $LT\to\infty$. 

To determine $\lambda_{\rm c}$, we perform a simultaneous fit to the eight data points at $LT = 18$--$10$ and $n=1,2$ with the fit function Eq.~\eqref{eq:ReLYZ_crit}, where $\lambda_{\rm c}$, $B_1$ and $B_2$ are the fit parameters. The fit results are shown by the solid and dashed lines for $n=1$ and $2$, respectively, in Fig.~\ref{fig:lambdac} together with their error bands. The fit has $\chi^2/{\rm dof} = 1.35$ with five degrees of freedom.
This fit gives 
\begin{align}
  \lambda_{\rm c}\times10^{4} = 6.959(36)(^{+83}_{-43}),
  \label{eq:lambdac}
\end{align}
where the first error is statistical, including the contribution propagated from the statistical error in $\beta_{\rm c}$, and the second is obtained by propagating the systematic error in $\beta_{\rm c}$.
The corresponding hopping parameter to Eq.~\eqref{eq:lambdac} is 
\begin{align}
  \kappa_{\rm c} = 0.087637(75)(^{+174}_{-90}),
  \label{eq:kappac}
\end{align}
where the meanings of the errors are the same as in Eq.~\eqref{eq:lambdac}.
The fit also gives $B_2/B_1 = X_2Y_2/X_1Y_1 = 3.19(18)$. Combining this result with $X_2/X_1 = r_{21}$ in Eq.~\eqref{eq:rnm_ising}, we obtain an estimate of another universal ratio
for the three-dimensional $Z(2)$ universality class,
\begin{align}
    \frac{Y_2}{Y_1} =1.32(7).
\end{align}

\begin{table}[bt]
  \centering
  \caption{Location of the heavy-quark CP for $N_{\rm f}=2$ and $N_t=6$ determined by the LYZR and Binder-cumulant methods. The first and second errors are statistical and systematic, respectively. }
  \label{tab:comparison}
  \begin{tabular}{llll}
    \hline
    Method & $\beta_{\rm c}$ & $\lambda_{\rm c}\times10^4$ & $\kappa_{\rm c}\times10^2$ \\
    \hline
    LYZR & $5.88183(6)(^{+7}_{-14})$ & $6.959(36)(^{+83}_{-43})$ & $8.764(8)(^{+17}_{-9})$ \\
    Binder~\cite{Ashikawa:2024njc} & $5.88180(5)(^{+0}_{-9})$ & $6.986(32)(^{+54}_{-0})$ & $8.769(7)(^{+11}_{-0})$ \\
    \hline
  \end{tabular}
\end{table}

\subsection{Comparison with Binder-cumulant method}

Finally, we compare the above results with those obtained by the Binder-cumulant method in Ref.~\cite{Ashikawa:2024njc}. 
Table~\ref{tab:comparison} summarizes our results in Eqs.~\eqref{eq:betac}--\eqref{eq:kappac} together with the corresponding values in Ref.~\cite{Ashikawa:2024njc}. 
The table shows that the two sets of results agree within statistical uncertainties, while the LYZR method yields systematic uncertainties that are about $50\%$ larger. 

The agreement between the two methods is nontrivial, because the LYZR and the Binder cumulant are subject to different finite-size corrections as discussed in Sec.~\ref{sec:lyzr_hqqcd}. Nevertheless, the two methods yield consistent estimates.
Since the two analyses are based on the same set of Monte Carlo simulations, their agreement provides a valuable cross-check of both methods and strengthens our confidence in the estimated location of the heavy-quark CP.

\section{Single-LYZ method}
\label{sec:single}

In Ref.~\cite{Wada:2025jpsj}, we proposed another intersection method called the single-LYZ method. 
Multiplying both sides of Eq.~\eqref{eq:ImLYZ} by $(LT)^{y_h}$, we obtain
\begin{align}
 S_n(\beta,LT) &= (LT)^{y_h}\,\Im\lambda_{\rm LY}^{(n)}(\beta,LT)
  \nonumber \\
 & = \frac{X_n}{a_{22}}
    + \frac{Y_n\det A}{a_{22}^2}\,(LT)^{y_t}\,\delta\beta
    + \cdots,
  \label{eq:single}
\end{align}
at the leading FSS. Similarly to Eq.~\eqref{eq:LYZR}, Eq.~\eqref{eq:single} shows that the rescaled LYZ $S_n(\beta,LT)$ for different $LT$ intersect at $\beta=\beta_{\rm c}$.
Therefore, this quantity can also be used to locate the CP through an intersection analysis.
Compared with the LYZR method introduced in Sec.~\ref{sec:lyzr}, this single-LYZ method has the following characteristics:
\begin{enumerate}
    \item Only one LYZ is required to construct $S_n(\beta,LT)$. Therefore, the method is applicable to systems in which only the first LYZ is numerically accessible.
    \item The value of the exponent $y_h$ must be known a priori, since it is used to define $S_n(\beta,LT)$. In the LYZR method, the factor $(LT)^{-y_h}$ cancels in the ratio of two LYZs.
    \item The value of $S_n(\beta,LT)$ at the intersection point, $X_n/a_{22}$,  is not a universal constant since it depends on the nonuniversal coefficient $a_{22}$, unlike $r_{nm}$ in the LYZR method.
\end{enumerate}

\begin{figure}[tb]
  \centering
  \includegraphics[width=0.48\textwidth]{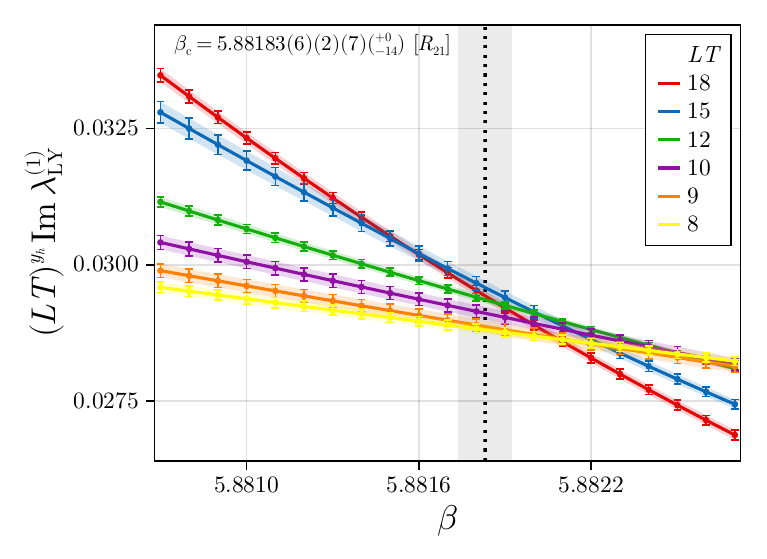}
  \caption{Rescaled first LYZ $S_1(\beta,LT)$ as a function of $\beta$ for $LT = 18$--$8$.
    The dotted line marks $\beta_{\rm c}$ of Eq.~\eqref{eq:betac}.}
  \label{fig:single}
\end{figure}

Figure~\ref{fig:single} shows $S_1(\beta,LT)$ as a function of $\beta$ together with statistical errors. The vertical dotted line marks $\beta=\beta_{\rm c}$ determined in the previous section. The range of the horizontal axis is the same as in Fig.~\ref{fig:lyzr}. 
One finds that the curves of $S_n(\beta,LT)$ for different $LT$ intersect near $\beta=\beta_{\rm c}$. This indicates that, as expected from Eq.~\eqref{eq:single}, the value of $\beta_{\rm c}$ can also be estimated using the single-LYZ method.

Comparing the behavior of $S_1(\beta,LT)$ with the LYZR in Fig.~\ref{fig:lyzr}, we find that $S_1(\beta,LT)$ behaves nonlinearly in the plotted range, while ${\cal R}_{21}(\beta,LT)$ behaves almost linearly. To quantify this difference, we introduce a quantity characterizing the degree of nonlinearity at $\beta=\beta_{\rm c}$~\cite{Wada:2025jpsj}, 
\begin{align}
  \mathcal{C}_f = (LT)^{-y_t}\,
    \frac{\partial^2 f/\partial\beta^2}{\partial f/\partial\beta}
    \bigg|_{\beta=\beta_{\rm c}},
  \label{eq:Cf}
\end{align}
where $f$ denotes either $S_1$ or ${\cal R}_{21}$. To numerically estimate Eq.~\eqref{eq:Cf}, we use the values of $f$ at three values of $\beta$, which are chosen in the same manner as in Sec.~\ref{sec:R21}, and determine $\mathcal{C}_f$ from the coefficients of the quadratic polynomial interpolating the three points. No fit analysis is required because the three points uniquely determine a quadratic function. Since no clear $LT$ dependence is observed, we average the results over the six values of $LT$. We obtain
\begin{align}
    \mathcal C_{S_1} = -1.92(11), &&
    \mathcal C_{\mathcal R_{21}} = -0.38(106),
    \label{eq:Cfresult}
\end{align}
where the errors include both statistical and systematic uncertainties. 

The fact that $\mathcal C_{S_1}\ne0$ indicates that the nonlinear term is non-negligible in the single-LYZ method at the statistical precision of the present study. Therefore, a quadratic term must be included in Eq.~\eqref{eq:single} when fitting the data, which makes the analysis more complex. In contrast, $\mathcal C_{\mathcal R_{21}}$ is consistent with zero within statistics, which supports the use of the linear approximation in $\beta$ adopted in Sec.~\ref{sec:R21}. We note that a similar trend was also found
in the three-dimensional Ising model~\cite{Wada:2025jpsj}.
In the present study, we do not attempt a precise determination of $\beta_{\rm c}$ using $S_n(\beta,LT)$, because it has already been determined in Sec.~\ref{sec:R21}. However, we emphasize that the intersection points in Fig.~\ref{fig:single} lie close to $\beta_{\rm c}$ determined by the LYZR method on the scale of the horizontal axis. This demonstrates the usefulness of the single-LYZ method for constraining $\beta_{\rm c}$, particularly when higher-order LYZs are numerically inaccessible.

\section{Conclusions}
\label{sec:conclusion}

In this paper, we have applied the Lee-Yang-zero ratio (LYZR) method~\cite{Wada:2024qsk} to
the critical point (CP) of QCD with heavy quark masses.
Lee-Yang zeros (LYZs) in the complex $\lambda$ plane with real $\beta$ have been numerically searched on lattices with $N_t=6$ and
aspect ratios up to $LT=N_x/\Nt=18$. We used the data set generated in Ref.~\cite{Ashikawa:2024njc} for the Binder-cumulant analysis of the heavy-quark CP, using Monte Carlo simulations based on the hopping-parameter expansion (HPE). This allows us to compare the results of the LYZR and Binder-cumulant methods directly under identical numerical conditions.

Constructing the LYZR ${\cal R}_{21}(\beta,LT)$ using the LYZs thus obtained, we performed the intersection analysis to determine the location of the heavy-quark CP in the $\beta$--$\lambda$ plane. We found that the numerical results have sizable deviations from the leading finite-size scaling (FSS) behavior of the three-dimensional $Z(2)$ universality class~\cite{Wada:2025jpsj} even at large aspect ratios $LT\gtrsim12$. We thus determined the critical values $\beta_{\rm c}$, $\lambda_{\rm c}$, and $\kappa_{\rm c}$ incorporating finite-size corrections to the leading FSS. As summarized in Table~\ref{tab:comparison}, our final results for the critical values agree with those obtained by the Binder-cumulant method~\cite{Ashikawa:2024njc} within the errors.
We have also applied the single-LYZ method~\cite{Wada:2025jpsj} to locate the CP. We found that the intersection points of the rescaled LYZs provide a good approximation to the location of the CP.

These results demonstrate that the LYZR and single-LYZ methods serve as useful tools for locating CPs. They play complementary roles to other approaches, such as the Binder-cumulant method, and provide valuable cross-checks that enhance the reliability of each analysis.
Although we have applied these methods separately in the present study, their combined use may provide more robust constraints on the location of a CP.

Several extensions of the present study are worth pursuing. For the heavy-quark CP, an important next step is the continuum extrapolation of the present results~\cite{Cuteri:2020yke}. Although the convergence of the HPE deteriorates as the lattice spacing decreases, the recently developed algorithm for evaluating higher-order terms in the HPE~\cite{Kitazawa:2026hpe} may enable an extension of the present approach to finer lattices.
The LYZR method can also be applied to other CPs in QCD. One example is the chiral phase transition in the chiral limit of two-flavor QCD, which is expected to belong to the $O(4)$ universality class, where LYZs in the complex quark-mass plane would play useful roles~\cite{Dimopoulos:2021vrk}. Another application is the search for the CP at physical quark masses and $\mu_{\rm B}>0$. Although determining the second LYZ in the complex $\mu_{\rm B}$ plane remains challenging~\cite{Clarke:2024ugt, Adam:2025pii}, the single-LYZ method may be applicable to this problem.
Finally, the LYZR method may be extended to tricritical points (TCPs). In QCD, TCPs are expected to appear in the chiral limit at $\mu_{\rm B}>0$ and at purely imaginary $\mu_{\rm B}$ in connection with the Roberge-Weiss symmetry~\cite{Philipsen:2021qji}. Such an extension requires a proper treatment of the analytic structure of the free energy near a TCP. Work in this direction is in progress and will be reported elsewhere.

\begin{acknowledgments}
This work was supported in part by JSPS KAKENHI Grant Numbers JP22K03593, JP24K07049, JP26KJ1395, and the Center for Gravitational Physics and Quantum Information (CGPQI) at Yukawa Institute for Theoretical Physics. This work was carried out using computational resources of the supercomputer Camphor3 at the Academic Center for Computing and Media Studies, Kyoto University, through the HPCI System Research Projects (Project ID: hp260166), and SQUID at D3 Center, The University of Osaka.

\end{acknowledgments}

\bibliographystyle{apsrev4-1}
\bibliography{bibliography}

\end{document}